\documentclass[lettersize, journal]{IEEEtran}
\usepackage[utf8]{inputenc}
\usepackage{graphicx}
\usepackage{cite}
\usepackage{picinpar}
\usepackage{booktabs}
\usepackage{amsmath}
\usepackage{caption}
\usepackage{url}
\usepackage{flushend}
\usepackage{colortbl}
\usepackage{soul}
\usepackage{multirow}
\usepackage{pifont}
\usepackage{color}
\usepackage{alltt}
\usepackage[hidelinks]{hyperref}
\usepackage{enumerate}
\usepackage{siunitx}
\usepackage{breakurl}
\usepackage{epstopdf}
\usepackage{pbox}
\usepackage{siunitx}
\usepackage{comment}
\usepackage{tikz}
\usepackage{pgfplots}
\pgfplotsset{compat=1.18}
\usepackage{float}
\usepackage{amssymb}
\usepackage{bm} 
\usepackage{array}
\usepackage{tcolorbox}
\tcbuselibrary{breakable}

\newcounter{algorithm}
\renewcommand{\thealgorithm}{\arabic{algorithm}}
\newcommand{\axisSet}{\{x,y,z\}}
\DeclareMathOperator{\sat}{sat}

\begin{document}
	\title{Liquid-Cooled 3D Helmholtz Coil System with Active Manifold Flow
	Control for Long-Duration Small-Scale Robotic Actuation}

\author{
Arjun Sharma, Sahibzada Shahroze Umar, and Xiaolong Liu$^*$%
\thanks{Arjun Sharma, Sahibzada Shahroze Umar, and Xiaolong Liu are with the
Department of Mechanical Engineering, Texas Tech University,
Lubbock, TX 79409, USA.}%
\thanks{\hspace*{-1em}*Corresponding author: Xiaolong Liu (email: xiaolong.liu@ttu.edu).\\
This work was supported in part by the National Science Foundation under Grant No. 2512394, in part by the Texas Tech HEF New Faculty Startup Fund.}
}

	\markboth{}{}

	\maketitle

	\begin{abstract}
		High-strength, uniform magnetic fields are required for precise magnetic actuation in small-scale robotic and biomedical systems, but resistive heating	limits continuous operation. This paper presents a tri-axial, reconfigurable, liquid-cooled Helmholtz coil platform with active manifold flow distribution and optimized internal baffles for thermal management. We model sustained operation as a coupled electromagnetic–thermal–hydraulic system in which coil geometry, current input, and cooling architecture are linked through a design-specific lumped conductance. CFD results are used to compare baffle geometries and identify the configuration that maximizes the effective heat-transfer coefficient under hydraulic constraints. 
        The system generates a combined field magnitude of 211 mT at 80 A under equal three-axis excitation, while the design workflow provides a practical methodology for extending field strength and operating duration in future active-cooled electromagnetic actuation platforms.
	\end{abstract}


	\definecolor{limegreen}{rgb}{0.2, 0.8, 0.2}
	\definecolor{forestgreen}{rgb}{0.13, 0.55, 0.13}
	\definecolor{greenhtml}{rgb}{0.0, 0.5, 0.0}

	\section{Introduction}

	The application of programmable, high strength uniform magnetic fields in
	three-dimensional space is critical for the development and operation of
	small-scale robotic systems
	\cite{nelson2010microrobots,yang2020magnetic,abbott2020magnetic,li2024automated}.
	It has attracted interest in the field for minimally invasive surgery \cite{kim2022telerobotic,ciuti2010robotic},
	targeted drug delivery \cite{li2018development,munoz2016magnetically}, lab-on-a-chip
	manipulation \cite{ghosh2009controlled,diller2013micro}, and biomedical
	applications \cite{sitti2015biomedical}. As these robots and devices are typically
	incorporate magnetic materials or composites \cite{hu2018small,xu2019millimeter},
	which allows precise, untethered, and reproducible control through
	externally applied magnetic fields. This displays promising potential for accessing
	hard-to-reach areas and navigating safely through complex environments \cite{kim2019ferromagnetic,kim2022magnetic,kim2022telerobotic}.
	However, because miniature robots possess limited magnetic volume and magnetic
	moment, high-strength, external magnetic field is required to produce sufficient	rotational torque to overcome viscous drag \cite{purcell2014life,abbott2020magnetic}
	and to support functional payload transport within complex environments\cite{kummer2010octomag,peyer2013bio}.

	A reasonable solution for generating a homogeneous, torque-dominant controllable
	magnetic field with minimal spatial variation is the Helmholtz coil configuration
	\cite{lin1953helmholtz}. It consists of two identical coils, coaxially placed
	and separated by a distance equal to their radius \cite{lin1953helmholtz,abbott2015parametric}.
	Multiple orthogonal coil pair can be combined to generate magnetic field
	vectors for 2- and 3-dimensional manipulation \cite{kummer2010octomag,RamosSebastian2021}.
	Since many actuation tasks require a system’s ability to sustain a high-strength,
	uniform magnetic field for extended periods, ranging from minutes to hours, without
	loss of performance \cite{RamosSebastian2021,Bahrami2025}. Nevertheless, meeting
	these additional demands remains a bottleneck, since prolonged, strong fields
	are typically accompanied by considerable thermal \cite{lin1953helmholtz} and
	eroded field stability issues \cite{Bahrami2025}. To make significant
	progress, it is fundamental to address the associated hurdles.

	\begin{figure}[t]
		\centering
		\includegraphics[width=\columnwidth]{
			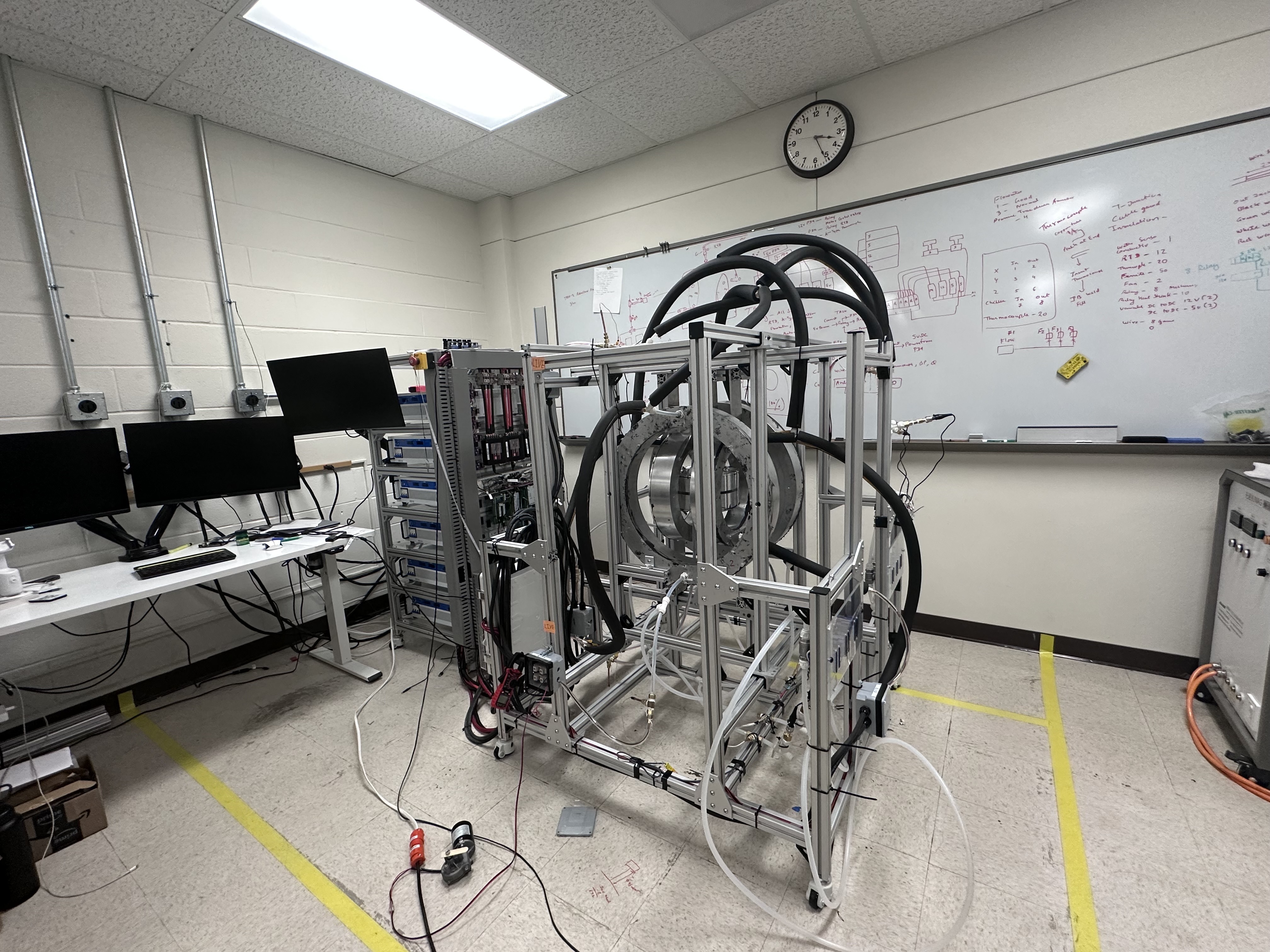
		}
		\caption{Liquid-cooled tri-axial Helmholtz coil platform integrating
		independent coil drives, active manifold-based cooling, and real-time
		sensing for sustained high-current operation.}
		\label{fig:3D_Helmholtz_Coil_System}
	\end{figure}

	Magnetic resonance imaging (MRI) systems are a typical example capable of
	generating extremely strong and highly uniform magnetic fields
	\cite{lvovsky2005superconducting,lvovsky2013novel}. However, the coil
	configuration used in MRI differs significantly from the classical Helmholtz
	geometry. Instead of a simple pair of coils, MRI uses a complex arrangement
	of multiple coaxial superconducting windings
	\cite{lvovsky2013novel,li2020electromagnetic}, carefully optimized and actively
	shimmed to enlarge the homogeneous region along a single axis (the bore
	direction)\cite{koch2009optimization}. This design provides the field strength
	and one-dimensional uniformity required over a 3D imaging volume, but it is
	not designed for programmable multi-axis vector magnetic actuation
	\cite{vartholomeos2011mri}. Moreover, achieving and maintaining such strong
	fields relies on superconductivity and cryogenic cooling, which involves liquid
	helium and liquid nitrogen \cite{lvovsky2005superconducting,lvovsky2013novel}.
	As this is standard approach for MRI systems, it becomes highly impractical in
	a laboratory environment because of the cost, large footprint, technical complexity,
	and the safety concerns associated with cryogenic liquids. By contrast,
	Helmholtz coils provide a simple and scalable setup for laboratory use when
	a uniform magnetic field is required\cite{abbott2015parametric,yang2020magnetic,kummer2010octomag}.

	Despite extensive work on Helmholtz coil systems for generating uniform magnetic
	fields, most efforts have focused on optimizing geometry, field strength, or
	control, while long-duration stability has remained only implicitly considered.
	High-power one-dimensional water-cooled pairs \cite{Lin1953} have
	demonstrated fields up to \SI{3.5}{T} with \SI{1700}{kW} input, sustaining \SI{10}{ppm}
	uniformity in an \SI{11}{cm} workspace by removing heat at \SI{25}{W/cm^{2}}.
	A modular tri-axial Helmholtz setup with a pulsed \SI{15}{kW} drive achieved
	\SI{60}{mT} fields with millisecond-scale current response in a centimeter-scale
	workspace \cite{Manos2025}. A stationary tri-axial actuation platform combining
	three Helmholtz pairs and a Maxwell pair \cite{Choi2013} enabled microrobot locomotion
	and drilling, yet details of field strength, stability, and workspace were
	not provided. Another 3-D Helmholtz coil system was designed for thermal conductivity
	measurements of magnetic nanofluids \cite{Alsangur2023}, generating
	rotatable fields up to \SI{40}{mT} in a \SI{37}{mm} cubic workspace with
	0.16\% uniformity. A water-jacketed three-axis system for microrobot
	locomotion \cite{RamosSebastian2021} generated both 3-D uniform and 3-D
	gradient fields, enabling 3-D rotational plus 1-D translational control in a
	\SI{56}{mm} cubic workspace with field strengths up to \SI{45}{mT}. A
	parametric framework for nested tri-axial coils was proposed
	\cite{Abbott2015}, covering both circular and square geometries with considerations
	of wire selection, packing efficiency, bending radius, power supply, inductance,
	and time response, but it remained theoretical without experimental validation
	or assessment of stability under extended operation. A 1-D Helmholtz coil
	system was constructed for cell biology studies \cite{Bahrami2025}, with copper
	coils enclosed in sealed 3D-printed casings and cooled by \SI{4}{m} of tubing
	connected to inlet and outlet ports on the same edge. The system kept coil
	heating below \SI{0.1}{\celsius} at \SI{1}{A}, provided fields up to \SI{15}{mT}
	in a \SI{27}{mm} cubic workspace, and demonstrated that weak magnetic fields
	alter cytoskeletal dynamics in vascular smooth muscle cells.

	Prior electromagnetic systems have demonstrated generation and control of 1-D
	to 3-D uniform magnetic fields and their applications in robotics and
	biomedical engineering, but it is still uncertain how far their performance can
	be extended within real laboratory constraints. In practice, stronger fields
	demand more turns and higher currents, which add inductance, increase heating,
	and erode field stability; with fewer turns, higher-frequency operation is
	possible but field strength is sacrificed. What is still missing is a systematic
	understanding of these trade-offs, specifically how strong the field can be,
	how fast it can rotate, how stable it can remain over long durations in a
	practical workspace, and how coil design and thermal management strategies can
	be refined to extend these limits.

	Our proposed system overcomes the limitations of prior coil platforms by combining
	reconfigurable geometry with active thermal management to sustain high-strength,
	long-duration, and uniform magnetic fields. This capability is crucial for
	small-scale magnetic robots, where reliable torque generation and multi-dimensional
	control must be maintained in viscous or otherwise demanding environments.

	While our present implementation is limited to \SI{80}{A}, achieving up to
	\SI{250}{mT} uniform fields in a \SI{70}{mm}$\times$\SI{70}{mm}$\times$\SI{70}{mm}
	workspace with the available power supply, our framework provides predictive
	insight into how stronger fields and longer operating times can be achieved with
	improved hardware, making the approach broadly scalable. To highlight the significance
	of this capability, we demonstrate and validate the system as both a
	practical actuation platform and a design guideline for future active-cooled
	Helmholtz coils, addressing fundamental questions on the limits of sustainable
	field generation while advancing automation in the untethered manipulation of
	small-scale robots.

	The main contributions of this work are as follows:
	\begin{enumerate}
		\item We establish a predictive framework that characterizes the relationship
			among coil geometry, current input, cooling efficiency, and
			field–workspace performance, providing a systematic way to assess the
			limits of actively cooled Helmholtz coils.

		\item We design and construct a reconfigurable tri-axial coil system with
			active liquid cooling and optimized baffle structures, providing
			stable and uniform fields across a large 3-D workspace.

		\item We analyze the scalability of the system, showing how field
			strength and operating duration can be extended beyond the present
			laboratory limits, which are set by the available power supply and chiller
			capacity, thereby providing design guidelines for future coil
			platforms.

		\item An active manifold thermal controller was designed using proportional-integral
			(PI) regulation, anti-windup protection, Joule-heating feedforward,
			and error-weighted flow allocation. Experiments validate the controller
			against predicted operating times and thermal limits.
	\end{enumerate}

	\section{Problem Formulation}
	\label{sec:problem_formulation}

	We formulate the sustained operation of the liquid-cooled tri-axial
	Helmholtz coil system as a coupled electromagnetic–thermal–hydraulic problem.
	The objective is to determine the maximum admissible operating time $t_{op}$
	subject to magnetic field requirements, temperature limits, and hydraulic constraints.
	The formulation integrates three interconnected components: (i) electromagnetic
	geometric parameterization of the Helmholtz coils, (ii) runtime evaluation
	under coupled thermal and hydraulic constraints, and (iii) cooling-performance
	enhancement through design-driven changes in the effective thermal conductance
	$UA_{i}$. The electromagnetic and geometric parameterization is first
	defined as the basis for the subsequent thermal runtime evaluation.

	\subsection{Coil Design and Geometric Parameterization}
	\label{sec:coil_design}

	The magnetic field strength and electrical characteristics of a Helmholtz coil
	are determined by its geometric parameters and limited by Joule heating. For
	the present study, the coil geometry is fixed, and the generalized design
	relationships are summarized in Table~\ref{tab:Coil_Design_Parameters}. The cooling
	architecture influences the effective thermal conductance $G$. Here, $B_{\text{des}}$
	denotes the desired magnetic field strength (T), $I_{\text{rated}}$
	represents the rated coil current (A), ID is the inner diameter of the coil (m),
	$d_{\text{wire}}$ is the wire diameter (m), and $n_{\text{wire}}$ is the number
	of wire strands. Furthermore, $\mu_{0}$ denotes the permeability of free space
	($4\pi \times 1 0^{-7}$ H/m), and $\rho$ represents the electrical
	resistivity of copper at 20$^{\circ}$C ($1 .68 \times 10^{-8}\,\Omega \cdot$m).
	In addition, precise microrobot manipulation under torque-dominant actuation
	requires the magnetic field to remain spatially uniform within the workspace
	\cite{nelson2010microrobots}, expressed as
	$\frac{\|\mathbf{B}(\mathbf{r}) - \mathbf{B}_{c}\|}{\|\mathbf{B}_{c}\|}\leq \varepsilon$
	for $\mathbf{r}\in \Omega$, where $\mathbf{B}_{c}$ is the field at the workspace
	center, $\varepsilon$ is the allowable deviation (typically $\varepsilon < 0.
	05$ for 5\% uniformity), and $\Omega$ is the workspace volume.

	\begin{table}[!t]
		\renewcommand{\arraystretch}{1.5}
		\caption{Electromagnetic design relationships for Helmholtz coil
		parameters}
		\label{tab:Coil_Design_Parameters}
		\centering
		\footnotesize
		\begin{tabular}{ll}
			\toprule \textbf{Task}  & \textbf{Design Parameters}                                                                        \\
			\midrule

Desired Input & $B_{\text{des}}$, $I_{\text{rated}}$, ID, $H_{\text{coil}}$, $d_{\text{wire}}$, $n_{\text{wire}}$ \\
			Required Turns          & $N = \frac{B_{\text{des}}R_{\text{m}}5^{3/2}}{8\mu_{0}I_{\text{rated}}}$                          \\
			Axial Turns per Layer   & $n_{\text{axial}}= \left\lfloor \frac{H_{\text{coil}}}{d_{\text{wire}}}\right\rfloor$             \\
			Required Radial Layers  & $n_{\text{radial}}= \left\lceil \frac{N}{n_{\text{axial}}}\right\rceil$                           \\
			Outer Diameter          & $\text{OD}= \text{ID}+ 2\left(n_{\text{radial}}d_{\text{wire}}\right)$                            \\
			Mean Coil Radius        & $R_{\text{m}}= \frac{\text{ID}+\text{OD}}{4}$                                                     \\
			B-field                 & $B_{\text{achieved}}= \frac{8}{5^{3/2}}\frac{\mu_{0}N I_{\text{rated}}}{R_{\text{m}}}$            \\
			Single-Coil Resistance  & $R_{0}= \frac{8\rho N R_{\text{m}}}{n_{\text{wire}}d_{\text{wire}}^{2}}$                          \\
			\bottomrule
		\end{tabular}
	\end{table}

	\subsection{System Design with Operational Constraints}
	\label{sec:operational_constraints}

	The objective is to maximize the admissible operating horizon $t_{op}$ when
	the system operates under the maximum current $I(t)$ and coolant mass flow
	rate $\dot{m}(t)$. The electromagnetic requirement is enforced via the field-generation
	constraint \eqref{eq:I_max_final} together with the commanded-field
	condition $B(t) = B_{\text{max}}$ for all $t \in [0, t_{op}]$, ensuring the desired
	actuation is achieved throughout the operating interval.

	The complete coupled electromagnetic-thermal runtime maximization problem is
	formulated as:

	\noindent

	\vspace{3mm}
	\noindent
	\hrule
	\vspace{3mm}

	{\small
	\begin{equation}
		\max_{\mathbf{I}(\cdot),\mathbf{m}(\cdot)}\; t_{op}\notag
	\end{equation}
	\vspace{-3mm}

	\noindent

	\begin{equation}
		\mathbf{I}(t)= \mathbf{K}^{-1}\mathbf{B}(t), \quad \forall t\in[0,t_{op}]
		\label{eq:I_max_final}
	\end{equation}

	\noindent

	\begin{gather}
		\dot T_{c}= \frac{1}{C_{c}}\Big( I^{2}R_{0}\big[1+\alpha_{\rm Cu}(T_{c}-T
		_{\rm ref})\big]- UA(\dot m)(T_{c}-T_{f}) \Big) \label{eq:Tc_final}\\
		\dot T_{f}= \frac{1}{C_{f}}\Big( UA(\dot m)(T_{c}-T_{f}) + \dot m\,c_{p}(
		T_{\rm in}-T_{f}) \Big) \label{eq:Tf_final}\\
		z(0)=z_{0},\quad z=[T_{c}\;T_{f}]^{\top}\label{eq:IC_final}
	\end{gather}

	\noindent

	\begin{equation}
		T_{c}(t)\le T_{\max}-\Delta T_{hs},\quad \forall t\in[0,t_{op}] \label{eq:Tsafe_final}
	\end{equation}

	\noindent

	\begin{equation}
		\mathbf{I}_{\min}\le \mathbf{I}(t)\le \mathbf{I}_{\max},\quad 0\le \dot m
		(t)\le \dot m_{\max}\label{eq:bounds_final}
	\end{equation}

	\noindent

	\begin{equation}
		\Delta P(\dot m(t))\le \Delta P_{\lim}\label{eq:dp_final}
	\end{equation}

	\vspace{3mm}
	\noindent
	\hrule
	\vspace{3mm}

	The coupled coil--coolant thermal dynamics are represented by the two-state lumped
	model $\mathbf{z}(t) = [T_{c}(t) \, T_{f}(t)]^{\top}$, where the coil state
	evolves due to Joule heating $I(t)^{2}R(T_{c})$ with temperature-dependent
	resistance $R(T_{c}) = R_{0}[1 + \alpha_{\text{Cu}}(T_{c}- T_{\text{ref}})]$,
	and is cooled through convective exchange $UA(\dot{m})(T_{c}- T_{f})$ to the
	fluid; the fluid state rises due to this convective inflow and is regulated
	by enthalpy transport $\dot{m}c_{p}(T_{\text{in}}- T_{f})$.

	Safe operation is enforced through a hard state constraint
	$T_{c}(t) \leq T_{\max}- \Delta T_{\text{hs}}$ over the full horizon, while feasibility
	is maintained by actuator bounds $I_{\min}\leq I(t) \leq I_{\max}$,
	$0 \leq \dot{m}(t) \leq \dot{m}_{\max}$, and a pump/loop constraint $\Delta P
	(\dot{m}(t)) \leq \Delta P_{\text{lim}}$.

	\section{CFD-Informed Runtime Evaluation Framework}
	\label{sec:runtime_evaluation}

	The problem formulation developed in Section~II provides a reduced-order
	description of the coil and coolant temperature dynamics. In this section,
	the model is supplied with CFD-derived specific parameters from Section~\ref{sec:cfd_optimized_design}
	such as thermal conductance $UA_{i}$ to thermal model for evaluating the
	operating time for a given design $\mathcal{D}_{i}$ under allowable coil-temperature
	threshold.

	\begin{figure}[h]
		\centering
		\includegraphics[width=1\linewidth]{
			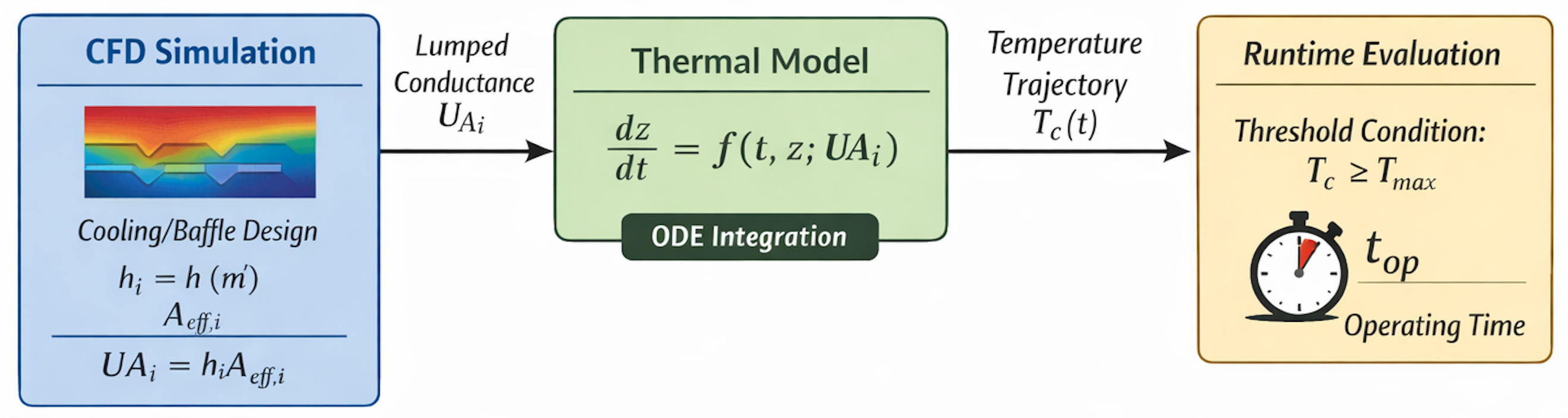
		}
		\caption{CFD-informed runtime evaluation framework.}
		\label{fig:Runtime_Evaluation_Framework}
	\end{figure}

	\subsection{Coupling with CFD-Derived Heat-Transfer Coefficients}
	\label{sec:Coupling_CFD}

	The CFD-to-runtime coupling is illustrated in Fig.~\ref{fig:Runtime_Evaluation_Framework}.
	For the $\mathcal{D}_{i}$-th cooling configuration, high-fidelity CFD simulations
	formulated in Section IV are used to determine the effective convective heat-transfer
	coefficient $h_{i}$. This coefficient captures the influence of the cooling-channel
	geometry, flow redistribution, boundary-layer disruption, and baffle-induced
	mixing. The CFD result is converted into a lumped thermal conductance as
	\begin{equation}
		UA_{i}= h_{i}A_{\mathrm{eff},i}, \label{eq:UA_cfd}
	\end{equation}
	where $A_{\mathrm{eff},i}$ is the effective heat-transfer area associated
	with the $\mathcal{D}_{i}$-th design. The conductance $UA_{i}$ is the coupling
	quantity transferred from the high-fidelity CFD model to the reduced-order runtime
	model. Once $UA_{i}$ is identified for a given design, it is treated as a constant
	parameter during the operating-time simulation.

	\subsection{Initial Conditions and Operating-Time Computation}
	\label{sec:Initial_conditions}

	For a given cooling configuration the initial conditions are set as constant
	as $I(t) = I_{0}$ and $\dot{m}( t) = \dot{m}_{0}$, and the convective conductance
	as a constant $UA(\dot{m}_{0}) = UA_{0}$. The initial state is
	$z (0 ) = z_{0}= [T_{c}(0) \quad T_{f}(0) ]^{\top}$, and the admissible coil
	temperature is limited to $T_{\max}= 40\,^{\circ}\mathrm{C}$ (or
	$T_{\max}- \Delta T_{\mathrm{hs}}$ if a safety margin is used). Under these
	assumptions, the governing ODEs define an initial value problem (IVP) whose solution
	uniquely determines the temperature trajectories $T_{c}(t)$ and $T_{f}(t)$ over
	time. The state vector is defined as

	\begin{equation}
		\mathbf{z}(t) =
		\begin{bmatrix}
			T_{c}(t) \\
			T_{f}(t)
		\end{bmatrix},
	\end{equation}
	and express the dynamics compactly as
	\begin{align}
		\dot{\mathbf{z}}(t) & = \mathbf{f}(\mathbf{z}(t),\mathbf{u}(t);\theta), \\
		\mathbf{z}(0)       & = \mathbf{z}_{0},
	\end{align}
	where $\mathbf{u}(t) =
	\begin{bmatrix}
		I(t)       \\
		\dot{m}(t)
	\end{bmatrix}$ and $\theta$ denotes the set of physical parameters and fixed
	operating conditions $(I_{0},\dot{m}_{0},UA_{i})$.

	\subsection{Operating--Time and Event--Based Runtime Evaluation}
	\label{subsec:event_runtime_evaluation}

	An adaptive explicit Runge--Kutta method is employed to ensure numerical stability
	and controlled local error tolerance. The operating time is defined as the
	earliest time when the coil temperature reaches the allowable limit:
	\begin{equation}
		t_{\mathrm{op}}:= \inf\{t \geq 0 : T_{c}(t) \geq T_{\max}\}.
	\end{equation}
	We compute $t_{\mathrm{op}}$ by event detection during numerical integration.
	Specifically, we define an event function $g(z) = T_{c}- T_{\max}$. The
	integrator advances $z(t)$ until the event condition $g(z(t)) = 0$ is met
	with positive crossing direction. At this point the integration terminates and
	the corresponding time is returned as $t_{\mathrm{op}}$. This event-based
	definition aligns the runtime metric directly with the governing ODE
	solution and enforces a physically meaningful safety limit.

	To compute $t_{op}$ in a numerically robust manner, an event-detection strategy
	is used during integration. Specifically, we monitor the event function
	\begin{equation}
		g(\mathbf{z}) = T_{c}- T_{\max},
	\end{equation}
	and terminate integration upon the first positive crossing.

	\subsection{Runtime Evaluation Algorithm}
	\label{subsec:runtime_algorithm}

	Algorithm~\ref{alg:runtime_evaluation} summarizes the event-based runtime
	evaluation procedure for a given design-specific thermal conductance
	$UA_{i}$.

	\vspace{0.5cm}
	\noindent
	\begin{tcolorbox}
        [colframe=black, colback=white, boxrule=0.75pt, left=4mm, right=4mm, top=4mm, bottom=4mm, breakable]  
		\refstepcounter{algorithm}
		\textbf{Algorithm~\thealgorithm} --- \textit{Runtime Evaluation with
		Design-Specific $UA$} \label{alg:runtime_evaluation} \textbf{Input:}
		\begin{itemize}
			\item Thermal parameters:
				$C_{c}, C_{f}, R_{0}, \alpha_{\mathrm{Cu}}, T_{\mathrm{ref}}, c_{p}
				, T_{\mathrm{in}}$

			\item Operating conditions: $I_{max}, \dot{m}_{0}$

			\item Design-specific conductance: $UA_{i}$

			\item Initial conditions: $T_{c}(0), T_{f}(0)$

			\item Temperature limit: $T_{\max}$
		\end{itemize}

		\textbf{Output:}
		\begin{itemize}
			\item Operating time $t_{\mathrm{op}}$

			\item Temperature trajectories $T_{c}(t), T_{f}(t)$
		\end{itemize}

		\vspace{0.2cm}
		\begin{tabbing}
			\qquad Set $UA \gets UA_{i}$ \quad \= \# design-specific thermal conductance                   \\
			\qquad Define state $z = [T_{c}, T_{f}]^{\top}$                                                \\
			\qquad Define dynamics $f(t,z;UA)$ using Eqs.~\eqref{eq:Tc_final}--\eqref{eq:Tf_final}         \\
			\qquad Define event function $g(z) = T_{c}- T_{\max}$                                          \\
			\qquad Initialize: $t \gets 0$, $z \gets z_{0}$                                                \\
			\qquad \textbf{while} $t < t_{\max}$ \textbf{do}                                               \\
			\qquad \qquad Integrate ODEs forward using Runge--Kutta:                                       \\
			\qquad \qquad \quad $z_{\mathrm{next}}, t_{\mathrm{next}}\gets \texttt{IntegrateODE}(f, z, t)$ \\
			\qquad \qquad \textbf{if} $g(z) < 0$ and $g(z_{\mathrm{next}}) \geq 0$ \textbf{then}           \\
			\qquad \qquad \quad Estimate crossing time and return $t_{\mathrm{op}}$                        \\
			\qquad \qquad \textbf{end if}                                                                  \\
			\qquad \qquad $z \gets z_{\mathrm{next}}$, \quad $t \gets t_{\mathrm{next}}$                   \\
			\qquad \textbf{end while}                                                                      \\
			\qquad \textbf{return} $t_{\mathrm{op}}= t_{\max}$
		\end{tabbing}
	\end{tcolorbox}
	\vspace{2mm}


	\section{CFD-Informed Evaluation of Cooling Configuration}
	\label{sec:cfd_cooling_evaluation}

	\subsection{Purpose of the CFD-Informed Evaluation}
	\label{subsec:cfd_purpose}

	Section~\ref{sec:runtime_evaluation} shows the runtime formulation hence the
	operating time primarily governed by design-specific conductance $UA_{i}$
	and cooling configuration. However, the cooling performance is strongly
	governed by the internal flow distribution inside the coil housing. In particular,
	local stagnation regions and nonuniform coolant flow can produce hot spots
	even when the total inlet flow rate is sufficiently large. Therefore, CFD is
	used as a design tool to select a configuration that enhance heat removal
	without exceeding the pump capacity or by redesigning electromagnetic coil
	geometry.

	\begin{table}[!t]
		\caption{Simulation and Experimental Case Validation}
		\label{tab:CFD_design_cases}
		\centering
		\renewcommand{\arraystretch}{1.2}
		\begin{tabular}{p{0.16\linewidth}p{0.74\linewidth}}
			\toprule \textbf{Case} & \textbf{Definition}                                                      \\
			\midrule Case 1        & Baseline simulation: X, Y, and Z without internal baffles.               \\
			Case 2                 & Optimized simulation: X-axis uses the selected baffle geometry.          \\
			Case 3                 & Experimental validation: X-axis with baffle and; Y and Z without baffle. \\
			\bottomrule
		\end{tabular}
	\end{table}

	\subsection{Simulation Cases and Comparison Protocol}
	\label{subsec:cfd_cases}

	The CFD-informed evaluation is organized using the cooling configurations
	summarized in Table~\ref{tab:CFD_design_cases} shows three design cases. Case~1
	represents the baseline configuration without baffles for all three axes,
	Case~2 introduces baffles only in the X-axis coil Y- and Z-axis cooling configurations
	remains unchanged. Thus it evaluate whether the modified internal flow path
	can reduce the X-axis thermal bottleneck without requiring a complete
	redesign. Case~3 corresponds to the experimental validation configuration and
	is discussed later in Section~\ref{sec:experimental_validation}. All the
	geometric and electrical parameters as mentioned in Table~\ref{tab:coil_specs}
	and same operating conditions are applied for simulation and experimental
	validation.

	\subsection{CFD Model and Simulation Setup}
	\label{subsec:cfd_model_setup}

	ANSYS Fluent was used to perform steady-state conjugate heat-transfer simulations.
	Single-phase water flow was imposed at the inlet with a velocity or mass-flow
	rate corresponding to the experimental cooling loop. The copper conductor region
	was modeled explicitly and assigned volumetric heat generation based on the electrical
	input power. A natural-convection boundary condition was applied to the
	external enclosure walls to represent heat exchange with the laboratory
	environment. The governing flow field was solved using the steady incompressible
	Reynolds-averaged Navier--Stokes formulation with the realizable $k$--$\varepsilon$
	turbulence model. A symmetry condition was applied along the chord plane to
	reduce computational cost while preserving flow physics. Mesh quality was maintained
	with orthogonality above 0.1 and skewness below 0.9 for stable convergence.

	\subsection{Candidate Cooling Geometries and Design Space}
	\label{subsec:baffle_design_space}

	Each coil is enclosed in an aluminum cooling casing through which coolant
	flows. In the baseline design, coolant flows through the available internal
	passage without additional flow-guiding structures as shown in Fig.~\ref{fig:baffle_schematic}
	a, h, and k. Although this configuration is simple, but the CFD results indicate
	that X-axis coil as the primary candidate for cooling improvement due to larger
	coil size and longer coolant path which makes the X-axis coil more sensitive
	to flow maldistribution.

	Therefore, baffles are introduced inside the X-axis cooling housing not to
	increase the total coolant flow rate. Instead, their purpose is to
	redistribute the existing flow more effectively. By guiding the coolant across
	the heated surfaces, the baffles increase local coolant interaction with the
	coil and reduce stagnant regions
	\cite{webb2005enhanced,incropera1996fundamentals}. The candidate design set is
	denoted as
	\begin{equation}
		\mathcal{D}=\{d_{0},d_{1},\ldots,d_{M}\}, \label{eq:design_set}
	\end{equation}
	where $d_{0}$ is the no-baffle baseline and $d_{j}$, $j\geq1$, are baffled configurations.

	\begin{figure*}[t]
		\centering
		\includegraphics[width=0.99\textwidth]{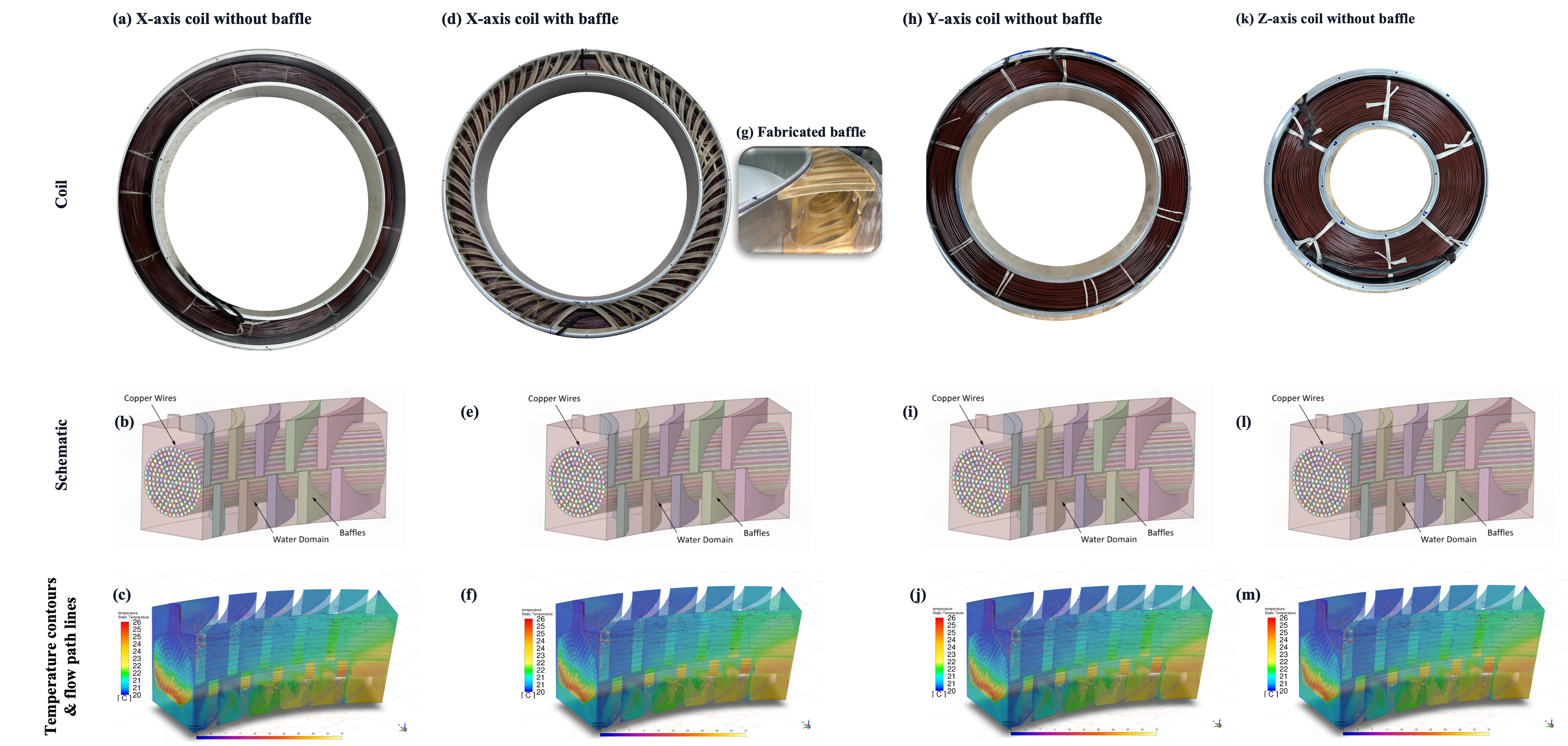}
		\caption{Representative curved split-baffle geometry used in CFD
		simulations and experimental fabrication. Baffles were manufactured using
		a Formlabs Form 3 high-temperature resin 3D printer, followed by UV
		curing and surface post-processing to ensure dimensional stability and
		thermal resistance.}
		\label{fig:baffle_schematic}
	\end{figure*}

	\subsection{Baffle Geometry and Design Variables}
	\label{subsec:baffle_geometry and design_variables}

	The current study uses a rectangular cross-sectional enclosure that holds a bundle
	of copper coils. Curved split baffles were selected to generate a helical-like
	shell side motion similar to that of a heat exchanger, with top and bottom split
	pieces. Figure~\ref{fig:baffle_schematic}(d) shows the representative curved
	split-baffle geometry used in the CFD model. The baffles can snugly fit into
	the coil, achieving both a tight assembly and a support for the massive coil.
	Three geometric parameters were varied to achieve breakup of the thermal
	boundary layer and elimination of dead zones in the region:

	\begin{itemize}
		\item \textbf{Baffle pitch} (angular spacing between successive baffles):
			$11^{\circ}$, $8^{\circ}$ (baseline), $5^{\circ}$ and $2.5^{\circ}$.

		\item \textbf{Baffle curvature}: (0.25×, 0.5× - baseline - and 1× radius
			relative to outer enclosure).

		\item \textbf{Forward tilt}: titled forward w.r.t. by $15^{\circ}$ to
			promote axial advection.
	\end{itemize}

	A perforated baffle design was simulated with a similar curvature style but square
	converging vanes on the flow side for comparison purposes. A segment of
	$35^{\circ}$ degree of the whole coil enclosure was simulated, making use of
	symmetry conditions at one face (symmetry along the chord line), to reduce
	computational cost while maintaining flow physics and behavior.

	\subsection{Resulting Simulation Cases}
	\label{sec:resulting_simulation_cases}

	Three cases were considered to evaluate the effect of the baffle-guided cooling
	path. Case~1 represents the baseline cooling enclosure without internal
	baffles. Case~2 represents the modified X-axis cooling enclosure with the selected
	baffle geometry, while the Y- and Z-axis cooling paths remain unchanged from
	the baseline configuration. Case~3 uses the fabricated X-axis baffle
	configuration and compares the experimentally measured thermal response with
	the corresponding CFD prediction for validation. This improves the effective
	convective conductance $UA_{\mathrm{eff}}$ and lowers the maximum coil temperature
	for the same current and inlet flow condition.

	The optimized baffle design is evaluated using the same thermal loading and boundary
	conditions as the baseline case. This ensures that Case~1 and Case~2 can be
	compared directly.

	\begin{table*}
		[!t]
		\renewcommand{\arraystretch}{1.15}
		\setlength{\tabcolsep}{3pt}
		\scriptsize
		\caption{Performance Parameters for Different Baffle Configurations for
		X-Coil at $T_{\text{inlet}}= 5^{\circ}$C, $15^{\circ}$C, $20^{\circ}$C and
		$38^{\circ}$C}
		\label{tab:baffle_performance_X_coil}
		\centering
		\resizebox{\textwidth}{!}{%
		\begin{tabular}{lccccccc}
			\hline
			\textbf{Configuration}                                        & \textbf{Perf. Factor (x)} & \textbf{Nu} & \textbf{$h$ (W/m$^{2}$K)} & \textbf{$\Delta P$ (kPa)} & \textbf{Avg. Coil Temp (\si{\degreeCelsius})} & \textbf{Outlet Temp (\si{\degreeCelsius})} & \textbf{Index (Nu/$\Delta P^{1/3}$)} \\
			\hline
			No Baffles                                                    & 1.000                     & 5.44        & 149.15                    & 2.340                     & 29.64                        & 21.97                     & 0.410                                \\
			Curved 8° pitch ($R_{\mathrm{baffle}}=0.5R_{\mathrm{outer}}$) & 4.108                     & 22.44       & 615.35                    & 2.370                     & 23.25                        & 22.30                     & 1.683                                \\
			Straight 5° pitch ($T_{\text{inlet}}=20^{\circ}$C)            & 6.370                     & 34.95       & 958.40                    & 2.400                     & 22.37                        & 22.04                     & 2.610                                \\
			Straight 11° pitch ($T_{\text{inlet}}=20^{\circ}$C)           & 4.808                     & 26.46       & 725.63                    & 2.423                     & 22.92                        & 22.28                     & 1.970                                \\
			Forward tilt 15° with 8° pitch                                & 4.759                     & 25.94       & 711.43                    & 2.355                     & 22.96                        & 22.30                     & 1.950                                \\
			Curved ($R_{\mathrm{baffle}}=0.25R_{\mathrm{outer}}$)         & 4.737                     & 25.84       & 708.64                    & 2.361                     & 22.92                        & 22.18                     & 1.941                                \\
			Perforated (Curved 8° pitch)                                  & 3.181                     & 18.13       & 497.07                    & 2.688                     & 24.10                        & 21.89                     & 1.304                                \\
			Perforated (Flat)                                             & 2.747                     & 15.14       & 415.10                    & 2.432                     & 24.26                        & 22.30                     & 1.126                                \\
			Straight 2.5° pitch ($T_{\text{inlet}}=38^{\circ}$C)          & 8.507                     & 46.76       & 1282.21                   & 2.432                     & 22.15                        & 22.29                     & 3.486                                \\
			Straight 5° pitch ($T_{\text{inlet}}=38^{\circ}$C)            & 6.210                     & 34.07       & 934.36                    & 2.400                     & 40.34                        & 39.91                     & 2.545                                \\
			\hline
		\end{tabular}%
		}
	\end{table*}

	\begin{table*}
		[!t]
		\renewcommand{\arraystretch}{1.15}
		\setlength{\tabcolsep}{3pt}
		\scriptsize
		\caption{Performance Parameters for Baseline Configurations of X, Y and Z-Coil
		at $T_{\text{inlet}}= 5^{\circ}$C, $15^{\circ}$C, $20^{\circ}$C and
		$38^{\circ}$C}
		\label{tab:baseline_performance_XYZ_coil}
		\centering
		\resizebox{\textwidth}{!}{%
		\begin{tabular}{lccccccc}
			\hline
			\textbf{Configuration} & \textbf{Perf. Factor (x)} & \textbf{Nu} & \textbf{$h$ (W/m$^{2}$K)} & \textbf{$\Delta P$ (kPa)} & \textbf{Avg. Coil Temp (\si{\degreeCelsius}} & \textbf{Outlet Temp (\si{\degreeCelsius})} & \textbf{Index (Nu/$\Delta P^{1/3}$)} \\
			\hline
			X-Coil--No--Baffles    & 1.000                     & 5.44        & 149.15                    & 2.340                     & 29.64                        & 21.97                     & 0.410                                \\
			Y-Coil--No--Baffles    & 1.000                     & 5.44        & 149.15                    & 2.340                     & 29.64                        & 21.97                     & 0.410                                \\
			Z-Coil--No-Baffles     & 1.000                     & 5.44        & 149.15                    & 2.340                     & 29.64                        & 21.97                     & 0.410                                \\
			\hline
		\end{tabular}%
		}
	\end{table*}

	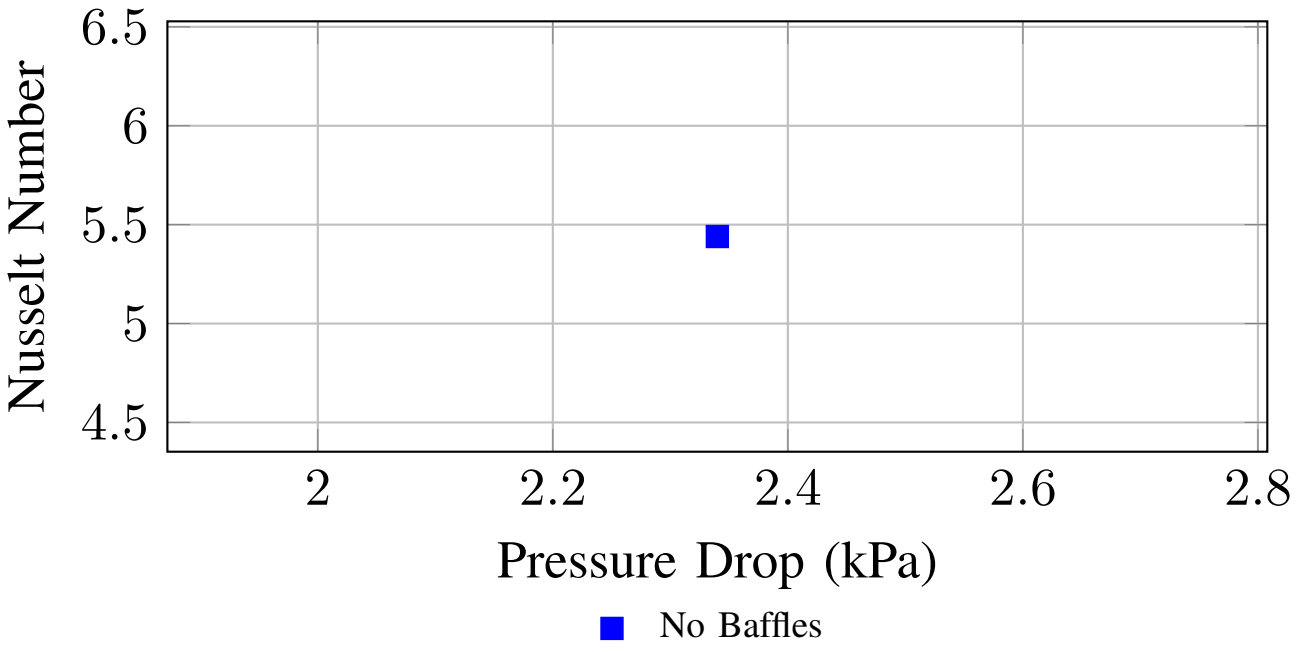
\begin{figure}[h]
		\centering
		\begin{tikzpicture}
			\begin{axis}[
				width=\columnwidth,
				height=0.50\columnwidth,
				xlabel={Pressure Drop (kPa)},
				ylabel={Nusselt Number},
				grid=both,
				mark size=2pt,
				legend style={ at={(0.5,-0.32)}, anchor=north, legend columns=2, column sep=0.5em, font=\scriptsize, draw=none },
				xlabel near ticks,
				ylabel near ticks,
				scaled ticks=false
			]
				\addplot[only marks, mark=square*, blue] coordinates {(2.340, 5.44)};
				\addlegendentry{No Baffles}
			\end{axis}
		\end{tikzpicture}
		\caption{Variation of Nusselt number with pressure drop for all
		simulated no baffle configurations for X, Y and Z-Coil.}
		\label{fig:nusselt_pressure_no_baffles}
	\end{figure}

	\begin{figure}[ht]
	\centering
	\begin{tikzpicture}
		\begin{axis}[
			width=\columnwidth,
			height=0.50\columnwidth,
			xlabel={Pressure Drop (kPa)},
			ylabel={Nusselt Number},
			xmin=2.30,
			xmax=2.80,
			ymin=0,
			ymax=50,
			grid=both,
			mark size=2pt,
			legend style={
				at={(0.5,-0.32)},
				anchor=north,
				legend columns=2,
				column sep=0.5em,
				font=\scriptsize,
				draw=none
			},
			xlabel near ticks,
			ylabel near ticks,
			scaled ticks=false
		]

			\addplot[only marks, mark=square*, blue]
			coordinates {(2.340,5.44)};
			\addlegendentry{No Baffles}

			\addplot[only marks, mark=triangle*, red]
			coordinates {(2.370,22.44)};
			\addlegendentry{Baffles $8^{\circ}$ Pitch, $0.5R$ Curv.}

			\addplot[only marks, mark=*, green]
			coordinates {(2.400,34.95)};
			\addlegendentry{Baffles $5^{\circ}$ Pitch}

			\addplot[only marks, mark=diamond*, black]
			coordinates {(2.423,26.46)};
			\addlegendentry{Baffles $11^{\circ}$ Pitch}

			\addplot[only marks, mark=o, cyan]
			coordinates {(2.355,25.94)};
			\addlegendentry{Baffles Fwd Tilt $15^{\circ}$, $8^{\circ}$ Pitch}

			\addplot[only marks, mark=x, magenta]
			coordinates {(2.361,25.84)};
			\addlegendentry{Baffles $0.25R$ Curv.}

			\addplot[only marks, mark=star, orange]
			coordinates {(2.688,18.13)};
			\addlegendentry{Baffles Perforated Angled/Arc}

			\addplot[only marks, mark=+, brown]
			coordinates {(2.747,15.14)};
			\addlegendentry{Baffles Perforated Flat}

			\addplot[only marks, mark=square*, blue!50!black]
			coordinates {(2.432,46.76)};
			\addlegendentry{
				Baffles $2.5^{\circ}$ Pitch
				($T_{\mathrm{inlet}}=38^{\circ}\mathrm{C}$)
			}

			\addplot[only marks, mark=triangle*, red!70!black]
			coordinates {(2.400,34.07)};
			\addlegendentry{
				Baffles $5^{\circ}$ Pitch
				($T_{\mathrm{inlet}}=38^{\circ}\mathrm{C}$)
			}

		\end{axis}
	\end{tikzpicture}
	\caption{Variation of Nusselt number with pressure drop for all
	simulated baffle configurations for the X-coil.}
	\label{fig:nusselt_pressure_baffles}
\end{figure}
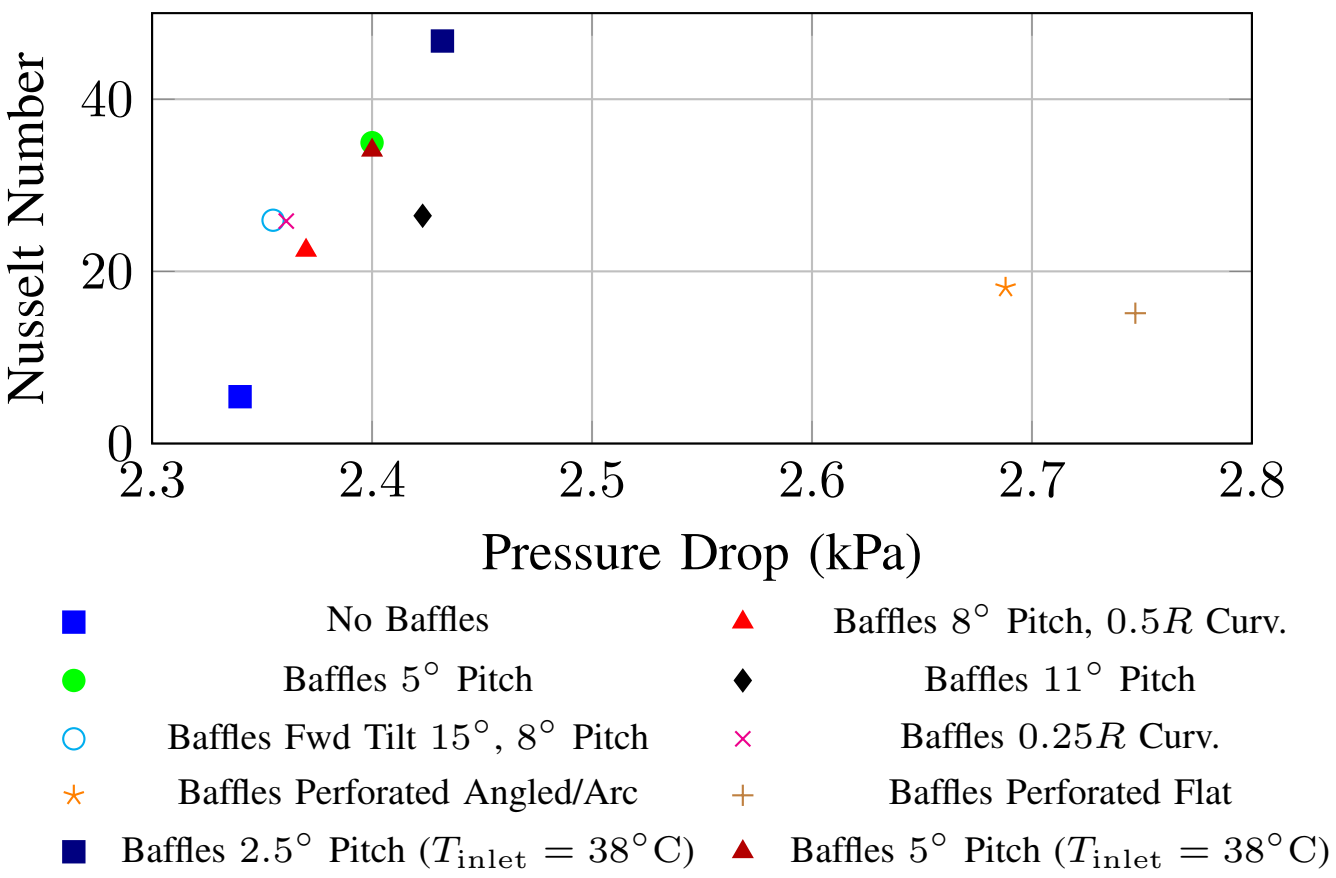

	\subsection{Thermo-Hydraulic Performance Comparison}
	\label{sec:thermo_hydraulic_performance}

	Table~\ref{tab:baffle_performance_X_coil} and Table~\ref{tab:baseline_performance_XYZ_coil}
	summarizes the CFD-predicted performance of configurations. Compared with
	the no-baffle baseline, all baffle designs increase the Nusselt number and effective
	heat-transfer coefficient, confirming that the internal baffles improve
	convective cooling inside the coil casing. However, baffle-induced flow
	disruption can also increase the pressure drop. Therefore, the designs are
	compared using both heat-transfer enhancement and hydraulic penalty.

	To quantify the trade-off between heat-transfer enhancement and pressure
	loss, the thermo-hydraulic index is defined as
	\begin{equation}
		\Pi_{i}= \frac{Nu_{i}}{(\Delta P_{i})^{1/3}}.
	\end{equation}
	A higher value of $\Pi_{i}$ indicates stronger convective enhancement for a given
	pressure-drop penalty. As shown in Fig.~\ref{fig:nusselt_pressure_baffles},
	reducing the baffle pitch generally increases the Nusselt number because the
	flow is more strongly redirected across the heated conductor region. Among the
	simulated cases, the straight 2.5$^{\circ}$ pitch configuration provides the
	largest Nusselt number and the highest thermo-hydraulic index while maintaining
	a pressure drop within the allowable range of the cooling loop. This
	configuration is therefore selected as the optimized baffle design for
	fabrication and experimental integration.

	\subsection{Flow and Temperature Field Visualization}
	\label{sec:flow_temperature_visualization}

	Figure~\ref{fig:baffle_schematic}(c), (f),(j) and (m) shows the temperature contours
	and flow pathlines for the optimized baffle configuration. The pathlines
	indicate that the baffles generate secondary flow structures and
	recirculation zones that increase coolant interaction with the heated
	conductor region. This behavior reduces local thermal stagnation and produces
	a more effective heat-transfer path between the copper conductors and coolant.
	The temperature contours further show that the optimized baffle
	configuration lowers the peak conductor temperature compared with the smooth-channel
	baseline.

	\subsection{CFD Model and Parameter Extraction to Algorithm~\ref{alg:runtime_evaluation}}
	\label{sec:cfd_model_parameter_extraction}

	Algorithm~\ref{alg:cfd_screening} summarizes the CFD-based screening procedure
	for selecting the optimal cooling configuration and corresponding mass-flow rate.
	The algorithm iterates through each candidate cooling configuration and mass-flow
	rate, computes the effective conductance $UA_{ij}$ and thermo-hydraulic index
	$\Pi_{ij}$, and checks if the pressure drop $\Delta P_{ij}$ is within the
	specified limit $\Delta P_{\lim}$. If feasible, the configuration is stored
	in the set $\mathcal{F}$. Finally, the configuration with the highest thermo-hydraulic
	index is selected, and its parameters are used as inputs to Algorithm~\ref{alg:runtime_evaluation}
	for operating-time evaluation.

	\vspace{0.5cm}
	\noindent
	\begin{tcolorbox}
        [colframe=black, colback=white, boxrule=0.75pt,left=4mm, right=4mm, top=4mm, bottom=4mm, breakable]
		\refstepcounter{algorithm}
		\textbf{Algorithm~\thealgorithm} --- \textit{CFD-Based Screening of
		Cooling Configurations} \label{alg:cfd_screening}

		\textbf{Input:}
		\begin{itemize}
			\item Candidate cooling configurations: $\mathcal{D}=\{1,\ldots,M\}$

			\item Candidate mass-flow rates:
				$\mathcal{M}=\{\dot{m}_{1},\ldots,\dot{m}_{N}\}$

			\item CFD-derived quantities for each pair $(i,j)$: $Nu_{ij}$, $h_{ij}$,
				$A_{\mathrm{eff},ij}$, and $\Delta P_{ij}$

			\item Pressure-drop limit: $\Delta P_{\lim}$
		\end{itemize}

		\textbf{Output:}
		\begin{itemize}
			\item Selected cooling configuration $i^{*}$

			\item Selected mass-flow rate $\dot{m}^{*}$

			\item CFD-derived conductance $UA^{*}$

			\item Corresponding pressure drop $\Delta P^{*}$
		\end{itemize}

		\vspace{0.2cm}
		\begin{tabbing}
			\qquad Initialize feasible set $\mathcal{F}\gets \varnothing$                              \\
			\qquad \textbf{for each} cooling configuration $i\in\mathcal{D}$ \textbf{do}               \\
			\qquad \qquad \textbf{for each} mass-flow rate $\dot{m}_{j}\in\mathcal{M}$ \textbf{do}     \\
			\qquad \qquad \quad Compute effective conductance $UA_{ij}\gets h_{ij}A_{\mathrm{eff},ij}$ \\
			\qquad \qquad \quad Compute thermo-hydraulic index                                         \\
			\qquad \qquad \quad $\Pi_{ij}\gets \dfrac{Nu_{ij}}{(\Delta P_{ij})^{1/3}}$                 \\
			\qquad \qquad \quad \textbf{if} $\Delta P_{ij}\leq \Delta P_{\lim}$ \textbf{then}          \\
			\qquad \qquad \qquad Store $(i,j,UA_{ij},\Delta P_{ij},\Pi_{ij})$ in $\mathcal{F}$         \\
			\qquad \qquad \quad \textbf{end if}                                                        \\
			\qquad \qquad \textbf{end for}                                                             \\
			\qquad \textbf{end for}                                                                    \\
			\qquad \textbf{if} $\mathcal{F}=\varnothing$ \textbf{then}                                 \\
			\qquad \qquad \textbf{return} no feasible cooling configuration                            \\
			\qquad \textbf{end if}                                                                     \\
			\qquad Select $(i^{*},j^{*})\gets \arg\max_{(i,j)\in\mathcal{F}}\Pi_{ij}$                  \\
			\qquad Set $\dot{m}^{*}\gets \dot{m}_{j^{*}}$                                              \\
			\qquad Set $UA^{*}\gets UA_{i^{*}j^{*}}$                                                   \\
			\qquad Set $\Delta P^{*}\gets \Delta P_{i^{*}j^{*}}$                                       \\
			\qquad Use $UA^{*}$ and $\dot{m}^{*}$ as inputs to Algorithm~\ref{alg:runtime_evaluation}  \\
			\qquad \textbf{return} $(i^{*},\dot{m}^{*},UA^{*},\Delta P^{*})$
		\end{tabbing}
	\end{tcolorbox}
	\vspace{2mm}

	The selected values $UA^{*}$ and $\dot{m}^{*}$ are subsequently used in
	Algorithm~\ref{alg:runtime_evaluation} to compute the corresponding
	operating time and temperature trajectories.

	\subsection{Fabrication and Integration into the X-Axis Coil}
	\label{sec:fabrication_integration}

	Based on the CFD performance comparison, the optimized baffle geometry was
	fabricated and integrated into the X-axis coil cooling enclosure. The baffles
	were manufactured using high-temperature resin additive manufacturing,
	followed by UV curing and surface post-processing to improve surface
	roughness. The fabricated baffle inserts were then installed inside the X-axis
	cooling casing before final coil assembly.

	Figure~\ref{fig:baffle_schematic}(d) and (g), shows the fabricated baffle components
	and their installation inside the X-axis coil enclosure. This fabricated X-axis
	configuration is used for experimental validation because it provides a
	direct comparison between Case 1 and Case 2 under the operating conditions. The
	Y- and Z-axis coils retain the smooth-channel cooling configuration and
	therefore serve as reference axes for validating the Case 1 baseline thermal
	model.

	\section{System Design and Configuration}

	\subsection{System Architecture Overview}
	\label{sec:system_overview} The platform integrates a total of six coils with
	an active flow distribution manifold, which is connected to a chiller
	coolant loop. There are six independent current amplifiers installed to control
	each coil independently, in which multi-channel temperature and flow
	measurement instrumentation is installed. The entire system is controlled and	monitored in real time using ROS 2.

	\subsection{Coil Specifications}
	\label{sec:em_design}

	Coil parameters are summarized in Table~\ref{tab:coil_specs}. All six coils are wound from four parallel strands of Class 200 enameled copper magnet wire (14	AWG). The X, Y, and Z pairs have progressively smaller mean radii to span	$\SI{70}{mm}\times \SI{70}{mm}\times\SI{70}{mm}$ workspace at center. The DC resistance of each coil	measured at terminals.

	The current density and dynamic response of each coil tailored to its
	operating envelope in order to achieve optimal performance and to match the	same workspace field. The Z coil, which has the smallest mean radius and the	highest field per ampere coefficient, is operated at the lowest current possible. This is due to the fact that the X coil has the largest mean radius, which needs to be operated at the highest current and consequently provides the highest absolute Joule heat load. Therefore, the per-access flow allocation policy that is discussed in Section 4 shows that more flow allocation is required at the x-axis, and hence we have installed baffles to increase the heat transfer coefficient
	and to make the x-coil more efficient.

	\subsection{Active Cooling Architecture}
	\label{sec:active_cooling}

	The cooling loop is illustrated in Fig.~\ref{fig:active_cooling_system}. Deionized water (ASTM Type II) is supplied by a chiller at $T_{\text{in}}= \SI{5}{\celsius}$ to $\SI{15}{\celsius}$ at a total flow of $\sim\SI{5}{\ldots 17}{L/min}$, providing a verified $>$\,30\% margin over the worst-case heat load at peak operation. Coolant enters into active manifold; each branch carries a motorized ball valve	whose position $v_{i}\in[0,1]$ is commanded by the thermal controller.
	Each branch feeds pair of coil casing. As X-axis operates at higher current therefore
	we have installed the angled-vortex (D3) baffle configuration selected in Section~\ref{sec:baffle_optimization}.
	Returns from all six casings merge in the return manifold and pass through a
	bypass valve before returning to the chiller. The bypass valve is adjusted to
	maintain a stable total flow and prevent pressure transients when individual
	branch valves open or close rapidly.

	In the return line, an Atlas Scientific EZO-EC conductivity sensor checks
	the integrity of the coolant. It has warning and critical levels at \SI{50}{\micro S/cm}
	and \SI{100}{\micro S/cm}, which find any DI-water contamination that could
	affect the electrical isolation. Additionally, inline turbine flow sensors
	are used to measure the flow per branch. Closed-cell foam insulation on the outside
	of metal casings lowers the risk of condensation at a temperature of 5 degrees
	Celsius, which is important when there is a lot of humidity.

	\begin{figure*}[t]
		\centering
		\includegraphics[width=0.8\textwidth]{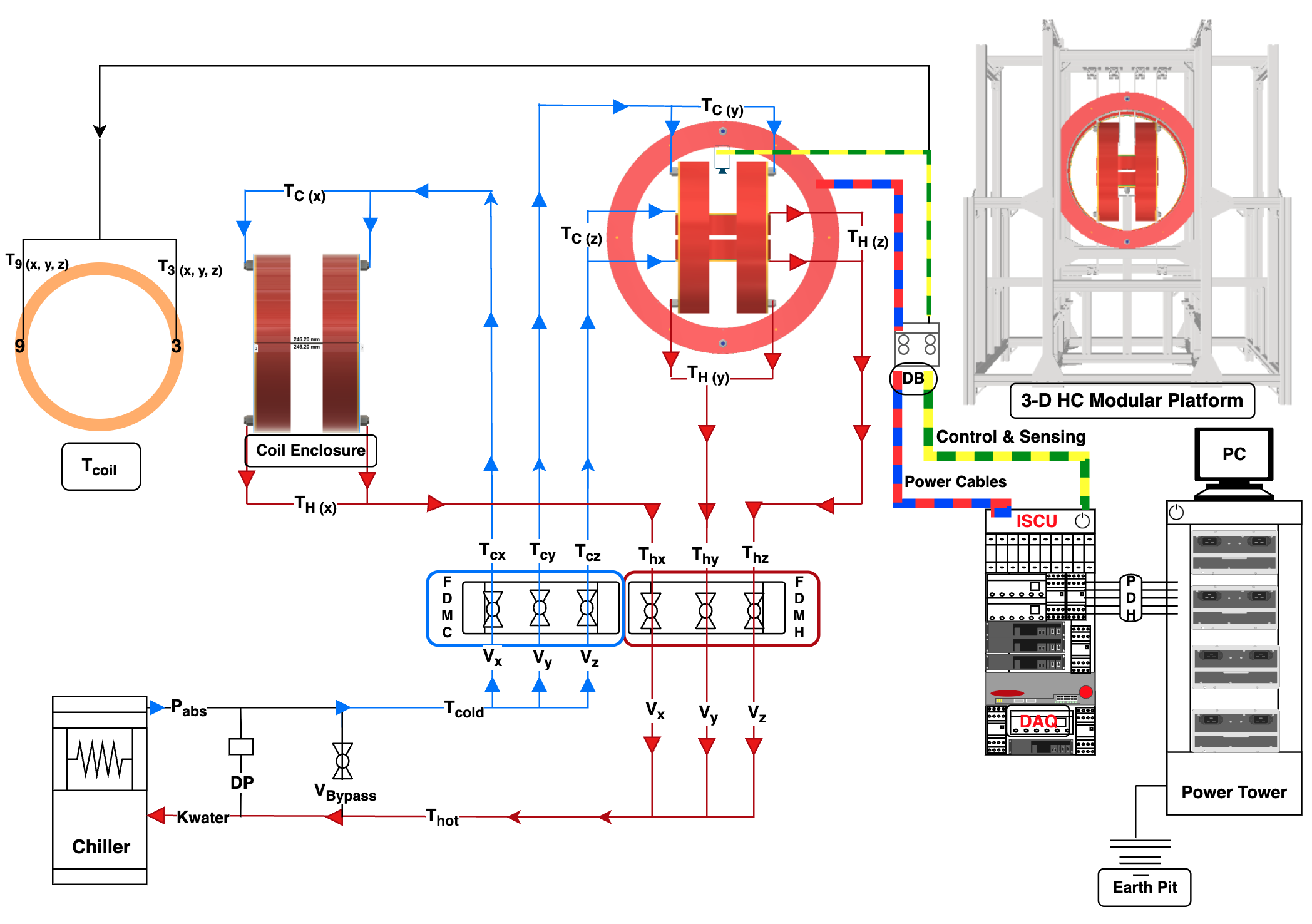}
		\caption{Schematic of the proposed active cooling system.}
		\label{fig:active_cooling_system}
	\end{figure*}

	\begin{table}[!t]
		\renewcommand{\arraystretch}{1.2}
		\caption{Tri-Axial Helmholtz Coil Specifications}
		\label{tab:coil_specs}
		\centering
		\begin{tabular}{lccc}
			\toprule \textbf{Parameter}    & \textbf{X-Axis} & \textbf{Y-Axis} & \textbf{Z-Axis} \\
			\midrule Mean radius, $R$ (mm) & 277.8           & 175.5           & 96.0            \\
			Coil separation (mm)           & 277.8           & 175.5           & 96.0            \\
			Turns per coil, $n$            & 197             & 272             & 220             \\
			Wire gauge (AWG)               & 14              & 14              & 14              \\
			Resistance, $R$ ($\Omega$)     & 1.14           & 0.656           & 0.3           \\
			Inductance, $L$ (mH)           & 47.7            & 53.7            & 12.1            \\
			Max current, $I_{\max}$ (A)    & 80              & 80              & 80              \\
			Field constant (mT/A)          & 0.6378          & 1.5524          & 2.0606          \\
			Time constant, $\tau$ (ms)     & 70.7            & 81.9            & 46.4            \\
			\bottomrule
		\end{tabular}
	\end{table}

	\subsection{Power Electronics and Instrumentation}
	Each coil is driven by a dedicated RoboClaw 2 x 200A motor controller
	operated in packet-serial mode. Regenerative clamp modules are installed on all
	six amplifier channels to protect the motor drivers from regenerative voltage
	transients and prevent damage during rapid current changes or field reversal.
	Operator-actuated emergency shutoff is implemented using axis-level
	miniature circuit breakers (MCBs), with each amplifier supplied through an isolated
	DC bus. Per-coil temperatures are measured using K-type thermocouples
	mounted on the inner-radius surface of each winding. The thermocouple signals
	are acquired using a National Instruments NI-9213 module installed in an NI-9189
	cDAQ chassis, with hardware \SI{60}{Hz} noise rejection enabled. Arduino-based
	sensor nodes and NI-9204 analog input modules are used to sample coolant inlet
	and outlet temperatures, branch flow rates, and pump pressure.

	Magnetic-field calibration sweeps and uniformity measurements are performed using
	an AlphaLab GM2 Hall-effect gaussmeter. For analog acquisition, the gaussmeter
	output is measured in differential mode over a $\pm\SI{200}{mV}$ input range.

	\begin{table}[!t]
		\renewcommand{\arraystretch}{1.2}
		\caption{Active Cooling System Specifications}
		\label{tab:cooling_specs}
		\centering
		\begin{tabular}{lcc}
			\toprule \textbf{Component/Parameter} & \textbf{Specification}        & \textbf{Units} \\
			\midrule Coolant type                 & \textcolor{black}{Deionized-Water} & ---            \\
			Flow rate (total)                     & \textcolor{black}{17}              & L/min          \\
			Pump type                             & \textcolor{black}{Centrifugal}     & ---            \\
			Chiller capacity                      & \textcolor{black}{3700}            & W              \\
			Reservoir volume                      & \textcolor{black}{6}               & L              \\
			Channel diameter (manifold)           & \textcolor{black}{8--12}           & mm             \\
			\bottomrule
		\end{tabular}
	\end{table}

	\section{Active Manifold Thermal Control}
	\label{sec:active_manifold_control}

	The active manifold controller regulates coil temperatures during sustained
	and simultaneous multi-axis magnetic actuation. The controller has four components:
	(i) per-axis PI temperature regulation with back-calculation anti-windup, (ii)
	Joule-heating feedforward, (iii) error- and heat-load-weighted flow priority
	allocation under shared-pump constraints, and (iv) a supervisory amplitude-reduction
	layer that derates the magnetic field when thermal limits are approached.

	\subsection{Control Objectives}
	\label{subsec:control_objectives}

	The primary thermal-control objective is to maintain all coil temperatures below
	the allowable limit $T_{max}$ while preserving the commanded magnetic field whenever
	possible. The secondary objective is to allocate coolant preferentially to
	the axis with the largest thermal demand. Because the total pump flow is shared
	among branches, equal valve commands do not necessarily produce equal
	thermal margins. The control policy must therefore account for both temperature
	error and instantaneous Joule heating.

	For each axis $i$, the measured temperature is $T_{i}(t)$, the valve command
	is $v_{i}(t)\in[0,1]$, and the instantaneous Joule heating estimate is
	\begin{equation}
		Q_{i}(t)=I_{i}^{2}(t)R_{i}(T_{i}). \label{eq:joule_heating_controller}
	\end{equation}
	The temperature setpoint is selected below the thermal limit as
	\begin{equation}
		T_{\mathrm{set}}=T_{\mathrm{amb}}+\gamma\left(T_{\max}-T_{\mathrm{amb}}\right
		),\quad 0<\gamma<1, \label{eq:temperature_setpoint}
	\end{equation}
	where $T_{\mathrm{amb}}$ is the reference ambient or initial coil
	temperature. If a fixed Celsius setpoint is preferred in implementation,
	$T_{\mathrm{set}}=32^{\circ}\mathrm{C}$ can be used for
	$T_{\max}=40^{\circ}\mathrm{C}$.

	\subsection{PI Controller with Anti-Windup and Joule-Heating Feedforward}
	\label{subsec:pi_antiwindup_feedforward}

	For each axis, the temperature error is
	\begin{equation}
		e_{i}(t)=T_{i}(t)-T_{\mathrm{set}}. \label{eq:temperature_error}
	\end{equation}
	The unsaturated valve command is
	\begin{equation}
		v_{i}^{\mathrm{unsat}}(t)=v_{i,\mathrm{nom}}+K_{p}e_{i}(t)+K_{i}\xi_{i}(t
		)+v_{i}^{\mathrm{ff}}(t), \label{eq:unsat_valve_command}
	\end{equation}
	where $v_{i,\mathrm{nom}}$ is the nominal valve opening, $K_{p}$ and $K_{i}$
	are PI gains, $\xi_{i}$ is the integrator state, and $v_{i}^{\mathrm{ff}}$ is
	the Joule-heating feedforward term. The saturated valve command is
	\begin{equation}
		v_{i}^{\mathrm{sat}}(t)=\sat\left(v_{i}^{\mathrm{unsat}}(t),0,1\right). \label{eq:saturated_valve_command}
	\end{equation}
	Back-calculation anti-windup is used to prevent integrator windup when the
	valve reaches its physical limits:
	\begin{equation}
		\dot{\xi}_{i}(t)=e_{i}(t)+\frac{1}{T_{\mathrm{aw}}}\left[v_{i}^{\mathrm{sat}}
		(t)-v_{i}^{\mathrm{unsat}}(t)\right], \label{eq:antiwindup}
	\end{equation}
	where $T_{\mathrm{aw}}$ is the anti-windup time constant. When the valve is
	not saturated, $v_{i}^{\mathrm{sat}}=v_{i}^{\mathrm{unsat}}$ and the controller
	behaves as a conventional PI regulator. When the valve saturates, the correction
	term drives the integrator toward the saturation boundary and improves recovery
	when the error changes sign.

	The feedforward term is defined as
	\begin{equation}
		v_{i}^{\mathrm{ff}}(t)=K_{\mathrm{ff}}Q_{i}(t)=K_{\mathrm{ff}}I_{i}^{2}(t
		)R_{i}(T_{i}), \label{eq:feedforward}
	\end{equation}
	where $K_{\mathrm{ff}}$ is a tunable gain. This term opens the valve in
	proportion to the measurable heat load before a large temperature rise is
	observed, reducing thermal lag during current transients.

	\subsection{Error-Weighted Flow Priority Allocation}
	\label{subsec:flow_priority_allocation}

	When multiple axes require cooling simultaneously, the total available flow must
	be distributed among the branches. A normalized thermal-risk term is defined
	as
	\begin{equation}
		r_{i}(t)=\frac{\max\left(T_{i}(t)-T_{\mathrm{set}},0\right)}{T_{max}-T_{\mathrm{set}}+\varepsilon_{T}}
		. \label{eq:thermal_risk}
	\end{equation}
	The priority weight for each axis is then
	\begin{equation}
		w_{i}(t)=\frac{r_{i}(t)+\lambda_{Q}Q_{i}(t)/Q_{\max}}{\sum_{k\in\axisSet}\left[r_{k}(t)+\lambda_{Q}Q_{k}(t)/Q_{\max}\right]+\varepsilon_{w}}
		, \label{eq:priority_weight}
	\end{equation}
	where $Q_{\max}$ is a normalization factor, $\lambda_{Q}$ is a tuning weight,
	and $\varepsilon_{w}$ avoids division by zero. This form gives higher priority
	to axes that are hotter, closer to the limit, or dissipating more power.

	The final valve command is scaled by this priority weight:
	\begin{equation}
		v_{i}(t)=\sat\left(v_{i}^{\mathrm{sat}}(t)\frac{w_{i}(t)}{\max_{k\in\axisSet}w_{k}(t)+\varepsilon_{w}}
		,0,1\right). \label{eq:allocated_valve_command}
	\end{equation}
	If the resulting flow distribution exceeds the pressure limit, all valve commands
	are proportionally reduced until $\Delta P\leq\Delta P_{\lim}$. This
	strategy gives higher flow to the hottest and highest-power axis while
	maintaining hydraulic feasibility.

	\subsection{Supervisory Amplitude Reduction and Safety Interlocks}
	\label{subsec:supervisory_safety}

	If all valves are fully open and temperatures continue to rise, the
	remaining control authority is reduction of the commanded magnetic-field
	amplitude. Let
	\begin{equation}
		T^{\star}(t)=\max_{i\in\axisSet}T_{i}(t) \label{eq:worst_case_temperature}
	\end{equation}
	be the worst-case coil temperature. The field command is scaled as
	\begin{equation}
		\mathbf{I}_{\mathrm{cmd}}(t)=\alpha(t)\mathbf{K}^{-1}\mathbf{B}_{\mathrm{ref}}
		(t), \label{eq:derated_current_command}
	\end{equation}
	where $\alpha(t)\in[0,1]$ is the supervisory derating factor. Three regimes are
	used:
	\begin{equation}
		\alpha(t)=
		\begin{cases}
			1,                                                     & T^{\star}<0.9T_{\max},              \\
			1-\beta_{w}\dfrac{T^{\star}-0.9T_{\max}}{0.1T_{\max}}, & 0.9T_{\max}\leq T^{\star}<T_{\max}, \\
			0,                                                     & T^{\star}\geq T_{\max},
		\end{cases}
		\label{eq:derating_factor}
	\end{equation}
	where $\beta_{w}$ is a warning-band gain. In the warning regime, the system
	maintains field direction but reduces field magnitude. In the critical regime,
	the commanded current is set to zero and the system enters a thermal
	recovery state.

	\begin{table}[!t]
		\caption{Safety Interlock Hierarchy}
		\label{tab:safety_interlocks}
		\centering
		\renewcommand{\arraystretch}{1.15}
		\begin{tabular}{p{0.17\linewidth}p{0.32\linewidth}p{0.39\linewidth}}
			\toprule \textbf{Level} & \textbf{Trigger}               & \textbf{Action}                     \\
			\midrule Hardware       & $|I_{i}|>I_{\max}$             & Current clamp or circuit protection \\
			Firmware                & $T_{i}>T_{\max}$               & Zero-current latch                  \\
			Software                & Thermal flag critical          & ROS~2 zero-current command          \\
			Cooling loop            & Conductivity or low-flow fault & Disable power and open bypass       \\
			Operator                & E-stop pressed                 & Full system shutdown                \\
			\bottomrule
		\end{tabular}
	\end{table}

	Algorithm~\ref{alg:active_manifold_control} summarizes the active manifold control
	logic.

	\vspace{0.5cm}
	\noindent
	\begin{tcolorbox}
        [colframe=black, colback=white, boxrule=0.75pt,left=4mm, right=4mm, top=4mm, bottom=4mm, breakable]
        \textbf{Algorithm 3} --- \textit{Active
		Manifold Thermal Control Loop} \label{alg:active_manifold_control}
		\textbf{Input:}
		\begin{itemize}
			\item Measured temperatures $T_{i}$

			\item Measured currents $I_{i}$

			\item Flow rates $\dot{m}_{i}$

			\item Pressure drop $\Delta P$

			\item Conductivity state

			\item Controller states $\xi_{i}$
		\end{itemize}

		\textbf{Output:}
		\begin{itemize}
			\item Valve commands $v_{i}$

			\item Supervisory amplitude factor $\alpha$
		\end{itemize}

		\vspace{0.2cm}
		\begin{tabbing}
			\qquad \textbf{for each} control period $T_{s}$ \textbf{do}                                                    \\
			\qquad \qquad \textbf{for each} axis $i\in\axisSet$ \textbf{do}                                                \\
			\qquad \qquad \quad Compute $Q_{i}=I_{i}^{2}R_{i}(T_{i})$ and $e_{i}=T_{i}-T_{\mathrm{set}}$                   \\
			\qquad \qquad \quad Compute $v_{i}^{\mathrm{unsat}}$ from \eqref{eq:unsat_valve_command}                       \\
			\qquad \qquad \quad Saturate $v_{i}^{\mathrm{unsat}}$ using \eqref{eq:saturated_valve_command}                 \\
			\qquad \qquad \quad Update the anti-windup integrator using \eqref{eq:antiwindup}                              \\
			\qquad \qquad \textbf{end for}                                                                                 \\
			\qquad \quad Compute priority weights $w_{i}$ using \eqref{eq:priority_weight}                                 \\
			\qquad \quad Apply allocated valve commands using \eqref{eq:allocated_valve_command}                           \\
			\qquad \quad \textbf{if} $\Delta P>\Delta P_{\lim}$ \textbf{then}                                              \\
			\qquad \qquad Reduce valve commands proportionally until                                                       \\
			\qquad \qquad the hydraulic constraint is satisfied                                                            \\
			\qquad \quad \textbf{end if}                                                                                   \\
			\qquad \quad Compute $T^{\star}=\max_{i\in\axisSet}T_{i}$ and update $\alpha$ using \eqref{eq:derating_factor} \\
			\qquad \quad Apply safety interlocks from Table~\ref{tab:safety_interlocks}                                    \\
			\qquad \textbf{end for}
		\end{tabbing}
	\end{tcolorbox}
	\vspace{2mm}

	\section{Experimental Validation}
	\label{sec:experimental_validation}

	This section presents experimental results that validate (i) the electromagnetic
	field characterization, (ii) the field uniformity within the prescribed 70~mm
	$\times$ 70~mm $\times$ 70~mm workspace, (iii) the evaluated sustained operating
	time against measured thermal response under representative loading, and (iv)
	sustained operation under the active manifold thermal controller. X-axis experiments
	employ the angled-vortex (D1) baffle configuration selected in Section~\ref{sec:baffle_optimization}
	and the operating parameters of Table~\ref{tab:operating_params}.

	\subsection{Magnetic Field Calibration}
	\label{sec:field_calibration}

	Magnetic field strength for each coil axis is characterized through direct
	measurement using a pre-calibrated Gaussmeter Model GM-2 (typical accuracy $\pm 3\%$ of reading). Measurements are conducted at the workspace center over a current range of 0~A to 40~A, with data collected at 5~A increments. Linear least-squares regression is applied to extract the effective field constant (calibration coefficient) $K_{i}$ for each axis, defined as $B_{i}= K_{i}I_{i}$ (units: G/A).

	The measured calibration constants are compiled in Table~\ref{tab:calibration_results}	along with analytical. Discrepancies are attributed to winding imperfections, irregular coil geometry, and flux leakage. Despite this, linearity is confirmed over the full operating range ($R^{2}> 0.99$), validating the linear-response
	assumption used in the field controller design.

	\subsection{Field Uniformity and Workspace Validation}
	\label{sec:field_uniformity}

	Field uniformity within the workspace is assessed through a 2D contour mapping	of the magnetic field magnitude across a 70~mm $\times$ 70~mm cross-section (YZ	plane at $X = 0$). Measurements are acquired on a regular 10~mm $\times$ 10~mm grid at a fixed Y-axis current of 40~A and zero current on X and Z axes.

	\subsection{Thermal Validation: Case 3}
	\label{subsec:thermal_validation_case3}

	Thermal validation is performed using the fabricated baffles for Case~3 configuration:
	the optimized baffle is installed in the X-axis cooling channel, while the Y-
	and Z-axis channels remain without baffles. This configuration is compared against
	the Case~1 and Case~2 simulation analysis. Under the same experimental
	parameters applied for the X, Y, and Z axes and it validates both the models
	as mentioned in section CFD.

	During each test, the commanded currents, inlet temperature, outlet temperatures, branch flow rates, coil temperatures, pressure drop, and conductivity are recorded.
	The measured temperature trajectories are compared against the reduced-order
	ODE prediction. The main metrics are steady-state temperature, time to reach
	90\% of steady state, maximum temperature, and time to reach $T_{max}$.

	\begin{table}[!t]
		\caption{Measured and Predicted Thermal Performance Metrics}
		\label{tab:thermal_metrics}
		\centering
		\renewcommand{\arraystretch}{1.15}
		\begin{tabular}{lccc}
			\toprule \textbf{Metric}                        & \textbf{Predicted} & \textbf{Measured} & \textbf{Error} \\
			\midrule Steady-state temperature ($^{\circ}$C) & [--]           & [--]          & [--]       \\
			Time to 90\% steady state (min)                 & [--]           & [--]          & [--]       \\
			Maximum temperature ($^{\circ}$C)               & [--]           & [--]          & [--]       \\
			Operating time to $T_{max}$ (min or h)            & [--]           & [--]          & [--]       \\
			\bottomrule
		\end{tabular}
	\end{table}

	The validation shows close agreement between simulated and measured Y/Z temperatures
	supports the baseline thermal model. It reports the enhancement in the X-axis
	response supports the CFD-selected baffle design.

	\subsection{Thermal Performance Validation}
	\label{sec:thermal_validation}

	Long-duration operation is validated through a continuous-run experiment at constant
	commanded current. The system is operated at representative actuation
	settings with simultaneous multi-axis current application, and coil temperatures
	are recorded continuously via embedded thermocouples at the innermost layer of
	each coil bundle (Section~\ref{sec:thermal_instrumentation}).

	Table~\ref{tab:thermal_results} summarizes key thermal metrics extracted
	from the continuous-run experiment, including time-to-$90\%$-steady-state,
	maximum measured temperature, predicted steady-state temperature, and
	thermal error. Agreement between measured and modeled temperatures confirms the lumped-parameter thermal model fidelity and justifies the design approach for	sustained-operation prediction.

	\begin{table}[!t]
		\renewcommand{\arraystretch}{1.2}
		\caption{Measured and Predicted Thermal Performance at 40~A Nominal
		Operation}
		\label{tab:thermal_results}
		\centering
		\scriptsize
		\begin{tabular}{lccc}
			\toprule \textbf{Metric}                        & \textbf{Predicted}                            & \textbf{Measured}                             & \textbf{Error}        \\
			\midrule Steady-State Temperature ($^{\circ}$C) & \textcolor{black}{[T$_{\infty,\mathrm{pred}}$]} & \textcolor{black}{[T$_{\infty,\mathrm{meas}}$]} & \textcolor{black}{[\%]} \\
			Time to 90\% Steady-State (min)                 & \textcolor{black}{[t$_{90,\mathrm{pred}}$]}     & \textcolor{black}{[t$_{90,\mathrm{meas}}$]}     & \textcolor{black}{[\%]} \\
			Maximum Temperature ($^{\circ}$C)               & \textcolor{black}{[T$_{\mathrm{max,pred}}$]}    & \textcolor{black}{[T$_{\mathrm{max,meas}}$]}    & \textcolor{black}{[\%]} \\
			Operating Time to T$_{\max}$ (h)                & \textcolor{black}{[t$_{\mathrm{op,pred}}$]}     & \textcolor{black}{[t$_{\mathrm{op,meas}}$]}     & \textcolor{black}{[\%]} \\
			\bottomrule
		\end{tabular}
	\end{table}

	\subsection{Active Thermal Controller Validation}
	\label{sec:controller_validation}

	The active manifold controller is validated under simultaneous multi-axis actuation. The test include a current trajectory that changes the heat load among axes, forcing the controller to redistribute coolant. The key validation signals	are coil temperature, valve position, branch flow rate, pressure drop, andsupervisory derating factor $\alpha(t)$. A successful controller validation shows that the coil temperatures remain
	below $T_{max}$, that valve commands remain bounded without integral windup,
	and that flow is preferentially directed toward the axis with the largest
	thermal demand. If the supervisory derating layer is triggered, the
	experiment will report the reduction in field amplitude and the subsequent
	thermal recovery.

	\begin{figure}[!t]
		\centering
		\caption{Active manifold controller validation under simultaneous multi-axis
		excitation. The figure should show measured coil temperatures, valve
		commands, branch flow rates, and thermal flags.}
		\label{fig:controller_validation}
	\end{figure}

	\subsection{System Comparison with Prior Work}
	\label{sec:system_comparison}

	Table~\ref{tab:comparison} compares the proposed platform with
	representative prior Helmholtz coil systems. The purpose of this comparison is
	not to claim the highest field in every category, because systems differ in
	scale, dimensionality, duty cycle, and cooling hardware. Instead, the comparison
	highlights the specific contribution of this work: a tri-axial, reconfigurable,
	liquid-cooled system that combines large-workspace uniform field generation
	with CFD-informed thermal design and active manifold flow control.


	\begin{table}[!t]
		\renewcommand{\arraystretch}{1.2}
		\caption{Comparison with Prior Helmholtz Coil Systems}
		\label{tab:comparison}
		\centering
		\scriptsize
		\begin{tabular}{lcccc}
			\toprule \textbf{System}                  & \textbf{Field} & \textbf{Workspace} & \textbf{Cooling}       & \textbf{Duration} \\
			                                          & (mT)           & (mm$^{3}$)         &                        &                   \\
			\midrule Lin \& Kaufmann \cite{Lin1953}   & 3500           & 110 (1D)           & Water                  & Continuous        \\
			Manos et al. \cite{Manos2025}             & 60             & cm-scale           & Passive                & Pulsed            \\
			Alsangur et al. \cite{Alsangur2023}       & 40             & 37$^{3}$           & Passive                & Limited           \\
			Ramos-Sebastian \cite{RamosSebastian2021} & 45             & 56$^{3}$           & Water-jacket           & --                \\
			Bahrami et al. \cite{Bahrami2025}         & 15             & 27$^{3}$           & Water                  & Continuous        \\
			\textbf{This work}                        & \textbf{250}   & \textbf{70$^{3}$}  & \textbf{Active liquid} & \textbf{[TODO]}   \\
			\bottomrule
		\end{tabular}
	\end{table}

	\subsection{Scalability Analysis}
	\label{sec:scalability}


	The reduced-order model also enables bounded scalability analysis. Instead of
	assuming unlimited resources, the system can be evaluated under specific
	upgraded hardware constraints, such as increased chiller capacity, increased
	pump head, lower inlet temperature, improved heat-transfer coefficient, or higher-current
	power supplies. For each scenario, the same runtime formulation is solved with
	updated values of $I_{\max}$, $\dot{m}_{\max}$, $\Delta P_{\lim}$, and $U A$.

	The scalability result should be reported as a feasible operating envelope
	rather than a single extrapolated field value. For example, the paper can
	plot admissible operating time as a function of commanded field magnitude
	for different chiller capacities. This directly answers the practical design
	question: how much additional field strength or runtime can be obtained by
	upgrading cooling or power electronics?

	\section{Conclusion, Limitations, and Future Work}
	\label{sec:conclusion}

	This paper presented a liquid-cooled tri-axial Helmholtz coil platform with active
	manifold flow control for sustained magnetic actuation of small-scale robotic
	systems. The main contribution is a coherent design and validation framework
	that links coil geometry, magnetic-field generation, Joule heating, CFD-derived
	heat-transfer enhancement, hydraulic feasibility, runtime prediction, and
	active thermal control.

	A coupled electromagnetic--thermal--hydraulic formulation was developed to
	predict the maximum admissible operating time under current, temperature,
	flow, and pressure constraints. CFD simulations were used to evaluate
	internal baffle candidates and extract effective heat-transfer coefficients,
	which were condensed into lumped thermal conductance values for reduced-order
	runtime prediction. The selected baffle geometry increased the effective
	heat-transfer coefficient relative to the smooth baseline while maintaining
	a small pressure-drop penalty. The resulting hardware integrates tri-axial coils,
	liquid-cooled casings, active manifold valves, distributed sensors, ROS~2-based
	supervision, and safety interlocks.

	The validation strategy was organized around three cases. Case~1 represents the
	simulated no-baffle baseline for all axes. Case~2 represents the simulated
	optimized configuration with the X-axis baffled and the Y/Z axes unbaffled. Case~3
	represents the fabricated experimental configuration. This structure allows
	the Y and Z axes to serve as internal controls for the baseline model while
	the X-axis validates the baffle improvement. Magnetic-field calibration and workspace
	mapping verify the electromagnetic performance, while thermal testing
	validates the runtime model and active manifold controller.

	The present implementation has several limitations. First, the maximum
	demonstrated current and continuous field strength are limited by the
	available power electronics, chiller capacity, pump capacity, and safe laboratory
	operating conditions. Second, the reduced-order thermal model relies on effective
	thermal parameters; therefore, its accuracy depends on careful calibration of
	$C_{c}$, $C_{f}$, $UA$, and the true electrical resistance of each driven
	coil branch. Third, the present controller focuses on thermal regulation and
	slow field commands; high-bandwidth rotating-field tracking requires additional
	treatment of coil inductance, amplifier dynamics, and multi-axis coupling.
	Fourth, the current validation installs the optimized baffle on the X-axis only,
	while the Y and Z axes remain in their baseline configurations.

	Future work will extend the platform in four directions. First, additional
	experiments will quantify runtime improvement over a wider range of currents,
	inlet temperatures, and flow rates. Second, the active manifold controller
	will be integrated with model-predictive thermal supervision to allocate
	cooling based on predicted future heat loads. Third, improved pump and
	chiller hardware will be used to validate the scalability predictions under
	bounded upgraded-resource scenarios. Finally, the platform will be used for
	closed-loop actuation of magnetic small-scale robots under sustained 3D
	field commands, connecting the thermal actuation envelope directly to robotic
	task performance.

	\bibliographystyle{IEEEtran}
    \bibliography{reference}
\end{document}